%% file: main.tex
\documentclass[a4paper]{llncs}

\usepackage[T1]{fontenc}
\usepackage{graphicx}
\usepackage{microtype}
\usepackage{amsmath,amssymb}
\usepackage{booktabs}
\usepackage{subcaption}
\usepackage{tikz}
\usepackage{pgfplots}
\pgfplotsset{compat=1.18}
\usetikzlibrary{positioning,arrows.meta,fit,backgrounds}
\definecolor{cData}{HTML}{4C5B70}
\definecolor{cFeat}{HTML}{2F6DB5}
\definecolor{cGraph}{HTML}{1B8A7A}
\definecolor{cModel}{HTML}{6A4C9C}
\definecolor{cOut}{HTML}{D9822B}
\definecolor{cEdge}{HTML}{2B2B2B}
\usepackage[hidelinks]{hyperref}
\graphicspath{{figures/}}
\begin{document}

\title{A Text-Attentive GCN for Scholarly Paper Recommendation on the AMiner Citation Network}
\titlerunning{A Text-Attentive GCN for Scholarly Paper Recommendation}

\author{Naman Chawla\inst{1}, Rachna Jain\inst{2}}
\authorrunning{N. Chawla and R. Jain}
\institute{Department of Computer Science and Engineering, BPIT, GGSIPU, Delhi, India\\
\email{namanchawla2404@gmail.com}
\and
Department of Computer Science and Engineering, BPIT, GGSIPU, Delhi, India\\
\email{rachnajain@bpitindia.com}}

\maketitle

\begin{abstract}
Researchers struggle to find relevant papers in a fast-growing literature. Text and relational signals are common inputs to paper recommenders, and we describe a pipeline that combines both. Papers form a graph whose edges come from shared authors and citations, and each paper carries term frequency-inverse document frequency (TF-IDF) features of its abstract together with bibliographic metadata. A graph convolutional network (GCN) encodes the graph, a text attention branch re-weights abstract terms, and the two outputs are fused into a paper embedding. Because the corpus has no relevance judgements, the model is trained to predict cluster-derived pseudo-labels, and recommendations are ranked by cosine similarity between embeddings. On a random subset of the AMiner citation network, the model reaches 92.2\% validation accuracy on the pseudo-label task. Treating a candidate as relevant when it is in the same cluster as the query, the rankings reach a mean reciprocal rank (MRR) of 0.902, a normalised discounted cumulative gain (NDCG) of 0.927 and an AUC-ROC of 0.882. These results indicate that the fused embedding preserves the topical structure of the corpus and facilitates accurate label-free retrieval.

\end{abstract}

\section{Introduction}

The quantity of published research articles increases every year and digital libraries like DBLP, CiteSeerX and Google Scholar currently index millions of publications. Keyword search produces large result lists which the researchers have to filter manually. Citation counts are a known criterion for the ranking of results in academic search engines~\cite{beel2009scholar}. Research-paper recommender systems try to assist by recommending publications that fit a reader's interest or the paper being read~\cite{beel2016survey}.

Current recommenders use two kinds of signal. Content-based approaches compare the content of articles, e.g.\ with term weighting~\cite{salton1988term} or neural text encoders~\cite{bhagavatula2018content,nair2021content}. Citation-based and collaborative methods exploit relations such as citation links, citation contexts or user histories~\cite{liu2015context,haruna2017collaborative,son2018mscn}. Text alone ignores the research community around a paper, and relations alone say little about a paper that has few links. A paper is better described by both what it says and how it is connected.

Graph neural networks (GNNs) combine the two naturally. A GCN~\cite{kipf2017gcn} updates each node representation from the features of its neighbours, so text features are smoothed over the collaboration and citation structure. GraphSAGE~\cite{hamilton2017graphsage} and PinSage~\cite{ying2018pinsage} show that this idea extends to inductive settings and to web-scale recommendation.

Our main contributions are:
\begin{itemize}
\item A text-attentive GCN which learns paper embeddings from a graph of shared-author and citation linkages merging graph structure with attention-weighted TF-IDF abstract words.
\item We propose a label-free training approach using cluster pseudo-labels and demonstrate its good ranking performance on the AMiner citation network.
\end{itemize}

\section{Related Work}
\label{sec:related}

\subsubsection{Content-based recommendations.}
RefSeer~\cite{huang2014refseer} employs a topic model for global recommendations and a learned citation translation model for local, context-aware recommendations. Labille et al.~\cite{labille2015conceptual} merge concept-based user profiles with an explicit publication-impact signal for CiteSeerX. Bhagavatula et al.~\cite{bhagavatula2018content} build neural text embeddings for citation retrieval and Nair et al.~\cite{nair2021content} integrate a gated recurrent unit with association-rule mining to propose articles.

\subsubsection{Recommendation via citation and collaboration.}
Liu et al.~\cite{liu2015context} use citation contexts in a collaborative filtering model and use association mining to measure paper similarity. A collaborative approach based on contextual metadata is proposed by Haruna et al.~\cite{haruna2017collaborative} and a citation-based recommender that mines a citation matrix for latent correlations is proposed by Haruna et al.~\cite{haruna2018citation}. Son and Kim~\cite{son2018mscn} propose to rank candidate references with a multi-level simultaneous citation network. Sakib et al.~\cite{sakib2020collaborative} apply citation context to mine hidden relations among papers. Dai et al.~\cite{dai2018lowrank} factorise paper and author affinity matrices under low-rank and sparse constraints, whereas Al-Hassan et al.~\cite{alhassan2024fusion} improve the similarity measure in collaborative filtering.

\begin{table}[!htb]
\centering
\caption{Signals used by representative paper recommendation approaches.}
\label{tab:compare}
\begin{tabular}{lcccc}
\toprule
Approach & Paper text & Citation links & Shared-author links & GNN \\
\midrule
RefSeer~\cite{huang2014refseer} & $\checkmark$ & $\checkmark$ & -- & -- \\
Bhagavatula et al.~\cite{bhagavatula2018content} & $\checkmark$ & $\checkmark$ & -- & -- \\
Nair et al.~\cite{nair2021content} & $\checkmark$ & -- & -- & -- \\
Son and Kim~\cite{son2018mscn} & -- & $\checkmark$ & -- & -- \\
LightGCN~\cite{he2020lightgcn} & -- & -- & -- & $\checkmark$ \\
\midrule
Ours & $\checkmark$ & $\checkmark$ & $\checkmark$ & $\checkmark$ \\
\bottomrule
\end{tabular}
\end{table}

\subsubsection{Network analysis and graph learning.}
Bihari and Pandia~\cite{bihari2015key} identify key authors with citation indices and centrality in a collaboration network, and Zhao et al.~\cite{zhao2019measuring} measure academic influence in a heterogeneous author-citation network. Pornprasit et al.~\cite{pornprasit2022citation} use citation network embeddings for citation recommendation, and Maurya et al.~\cite{maurya2021gnn} use GNNs to approximate betweenness and closeness centrality. PinSage~\cite{ying2018pinsage} and LightGCN~\cite{he2020lightgcn} apply graph convolution to user-item recommendation. Our work keeps the interpretable TF-IDF signal of content-based methods, adds collaboration and citation structure through a GCN, and lets an attention layer decide which abstract terms matter. We outline the signals employed by example techniques in Table~\ref{tab:compare}. To the best of our knowledge, our model is the only one among them which integrates paper content, citation links and shared-author links into a single graph neural network.

\section{Proposed Method}
\label{sec:method}

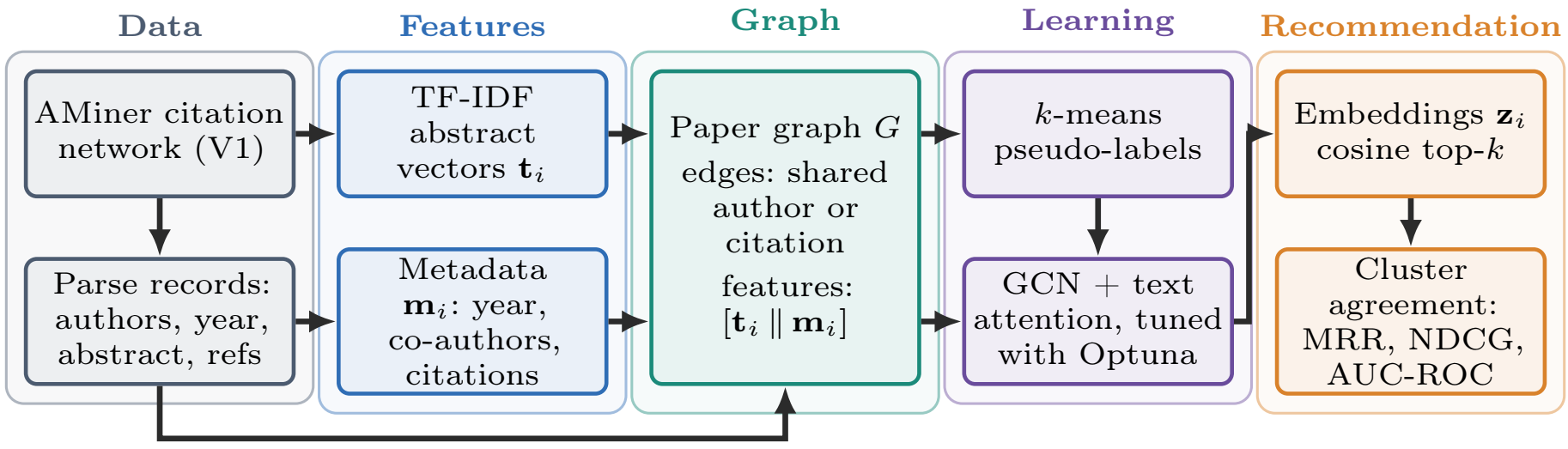
\begin{figure}[!htb]
\centering
\resizebox{\linewidth}{!}{\input{figures/tikz/pipeline.tex}}
\caption{The proposed pipeline overview. Parsed records output abstract text and metadata as the node properties of a paper graph constructed from shared authors and citations. The model is trained on $k$-means pseudo-labels and its embeddings are used to power cosine-similarity recommendation.}
\label{fig:pipeline}
\end{figure}

Let $\mathcal{P}=\{p_1,\dots,p_N\}$ be a corpus of papers, where each paper $p_i$ has a title, an author list $A_i$, a publication year, an abstract and a set of references. Given a query paper $q\in\mathcal{P}$, the goal is to return the $k$ other papers in $\mathcal{P}$ that are most relevant to $q$. Figure~\ref{fig:pipeline} shows the three stages of our approach, described in Sections~\ref{sec:graph}--\ref{sec:train}.

\subsection{Paper Graph and Node Features}
\label{sec:graph}

The importance of an article depends both on its content and on the research community it belongs to. We encode the two in a single graph. We build an undirected graph $G=(\mathcal{V},\mathcal{E})$ with a node for each paper and add an edge $(i,j)$ when papers $p_i$ and $p_j$ share at least one author ($A_i\cap A_j\neq\emptyset$) or when either paper cites the other. Shared authorship connects papers from the same research group, while citations connect papers with clear thematic reliance. For the purpose of descriptive analysis, an author-level co-authorship graph is constructed where authors are nodes and edges join collaborators.

Each node is associated with a feature vector $\mathbf{x}_i=[\mathbf{t}_i\,\|\,\mathbf{m}_i]$, where $\|$ denotes concatenation. The text part $\mathbf{t}_i\in\mathbb{R}^{d_t}$ is the TF-IDF vector of the abstract~\cite{salton1988term} after lower-casing and removing stop-words over the $d_t$ most common terms. The metadata portion $\mathbf{m}_i$ contains the normalised publication year, number of co-authors and citation count. TF-IDF retains the sparsity and interpretability of the text representation and the metadata provide bibliographic context not present in the abstract. Graphs are constructed using NetworkX~\cite{hagberg2008networkx} and transformed into the tensor format of PyTorch Geometric~\cite{fey2019pyg}.

\subsection{Text-Attentive Graph Convolutional Model}
\label{sec:model}

\begin{figure}[!htb]
\centering
\resizebox{\linewidth}{!}{\input{figures/tikz/architecture.tex}}
\caption{Architecture of the two-branch model. The structural branch applies $L$ GCN layers to the paper graph, and the text attention branch re-weights the TF-IDF vector with learned term weights $\boldsymbol{\alpha}_i$. The fused embedding $\mathbf{z}_i$ feeds a pseudo-label classifier during training and cosine ranking at inference.}
\label{fig:arch}
\end{figure}
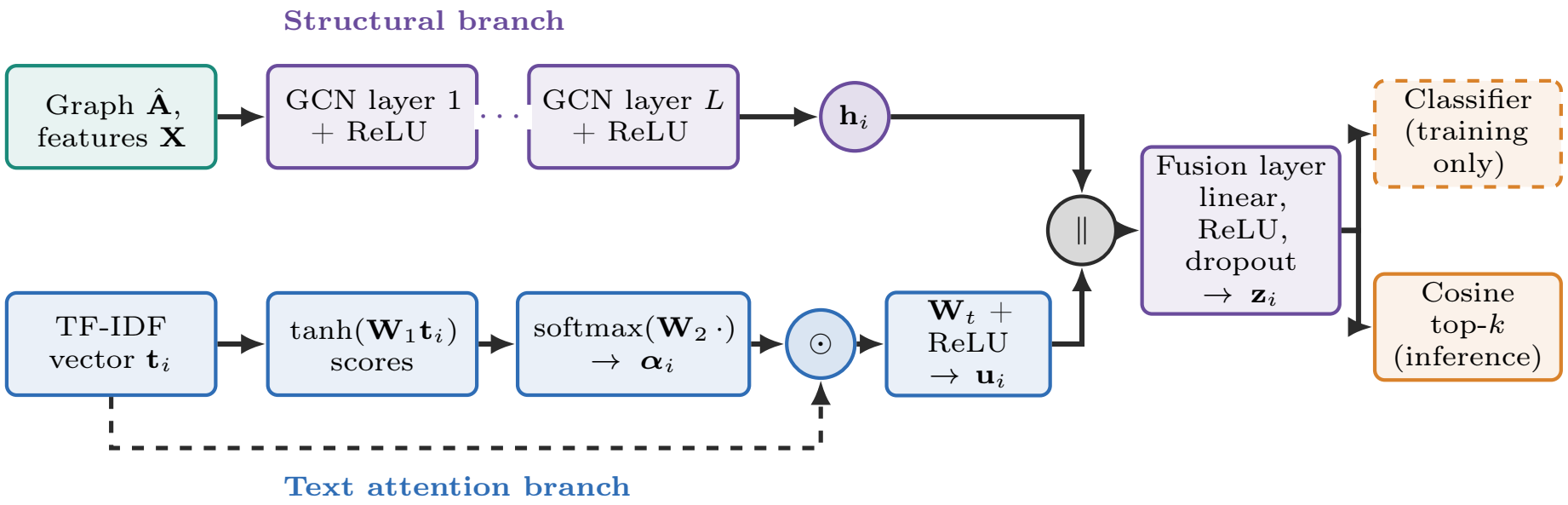

The model combines a structural branch, which propagates features along the graph, with a text attention branch, which decides which abstract terms matter (Fig.~\ref{fig:arch}). The structural branch is a stack of $L$ GCN layers~\cite{kipf2017gcn},
\begin{equation}
\mathbf{H}^{(l+1)}=\sigma\!\left(\hat{\mathbf{D}}^{-1/2}\hat{\mathbf{A}}\hat{\mathbf{D}}^{-1/2}\mathbf{H}^{(l)}\mathbf{W}^{(l)}\right),\qquad \mathbf{H}^{(0)}=\mathbf{X},
\end{equation}
where $\hat{\mathbf{A}}=\mathbf{A}+\mathbf{I}$ is the adjacency matrix with self-loops, $\hat{\mathbf{D}}$ is its degree matrix, $\mathbf{W}^{(l)}$ are learnable weights and $\sigma$ is the ReLU function. Each layer averages a paper's features with those of its co-authored and cited neighbours, so the row $\mathbf{h}_i=\mathbf{H}^{(L)}_i$ summarises the paper together with its graph neighbourhood.

Graph propagation treats all TF-IDF dimensions alike, yet generic words such as ``data'', ``based'' and ``paper'' receive high aggregate TF-IDF scores in our corpus. The text attention branch therefore learns a softmax distribution over the $d_t$ term dimensions, in the spirit of attention in neural sequence models~\cite{vaswani2017attention},
\begin{equation}
\boldsymbol{\alpha}_i=\operatorname{softmax}\!\left(\mathbf{W}_2\tanh(\mathbf{W}_1\mathbf{t}_i)\right),\qquad
\mathbf{u}_i=\sigma\!\left(\mathbf{W}_t(\boldsymbol{\alpha}_i\odot\mathbf{t}_i)\right),
\end{equation}
where $\odot$ is element-wise multiplication. The weights $\boldsymbol{\alpha}_i$ depend on the paper itself, so the same term can matter for one abstract and be suppressed for another. The two embeddings are then concatenated and passed through a fusion layer with dropout, $\mathbf{z}_i=\sigma(\mathbf{W}_c[\mathbf{h}_i\,\|\,\mathbf{u}_i]+\mathbf{b}_c)$, which yields the final paper embedding.

\subsection{Training and Recommendation}
\label{sec:train}

The corpus contains no relevance judgements, so the training signal is derived from the data. Papers are grouped into $C$ clusters with $k$-means~\cite{lloyd1982kmeans} on their feature vectors, and each cluster index serves as a pseudo-label. A linear softmax classifier on $\mathbf{z}_i$ is trained with the cross-entropy loss on a training split of nodes, while message passing runs over the full graph as in the standard transductive GCN setting~\cite{kipf2017gcn}. A disjoint validation split is used for monitoring. Hyperparameters, namely the learning rate, the dropout rate and the hidden sizes of the GCN branch and the fusion layer, are tuned with the tree-structured Parzen estimator of Optuna~\cite{akiba2019optuna}, using pseudo-label validation accuracy as the objective.

At inference the classifier is discarded. For a query paper $q$, every other paper $p_j$ is scored by the cosine similarity $s(q,p_j)=\mathbf{z}_q^{\top}\mathbf{z}_j/(\|\mathbf{z}_q\|\,\|\mathbf{z}_j\|)$, and the $k$ highest-scoring papers are returned.

\section{Experimental Setup}
\label{sec:setup}

\begin{figure}[!htb]
\centering
\begin{subfigure}[b]{0.55\linewidth}
  \centering
  \input{figures/tikz/yeardist.tex}
  \caption{Publication year distribution.}
  \label{fig:year}
\end{subfigure}\hfill
\begin{subfigure}[b]{0.40\linewidth}
  \centering
  \includegraphics[width=\linewidth]{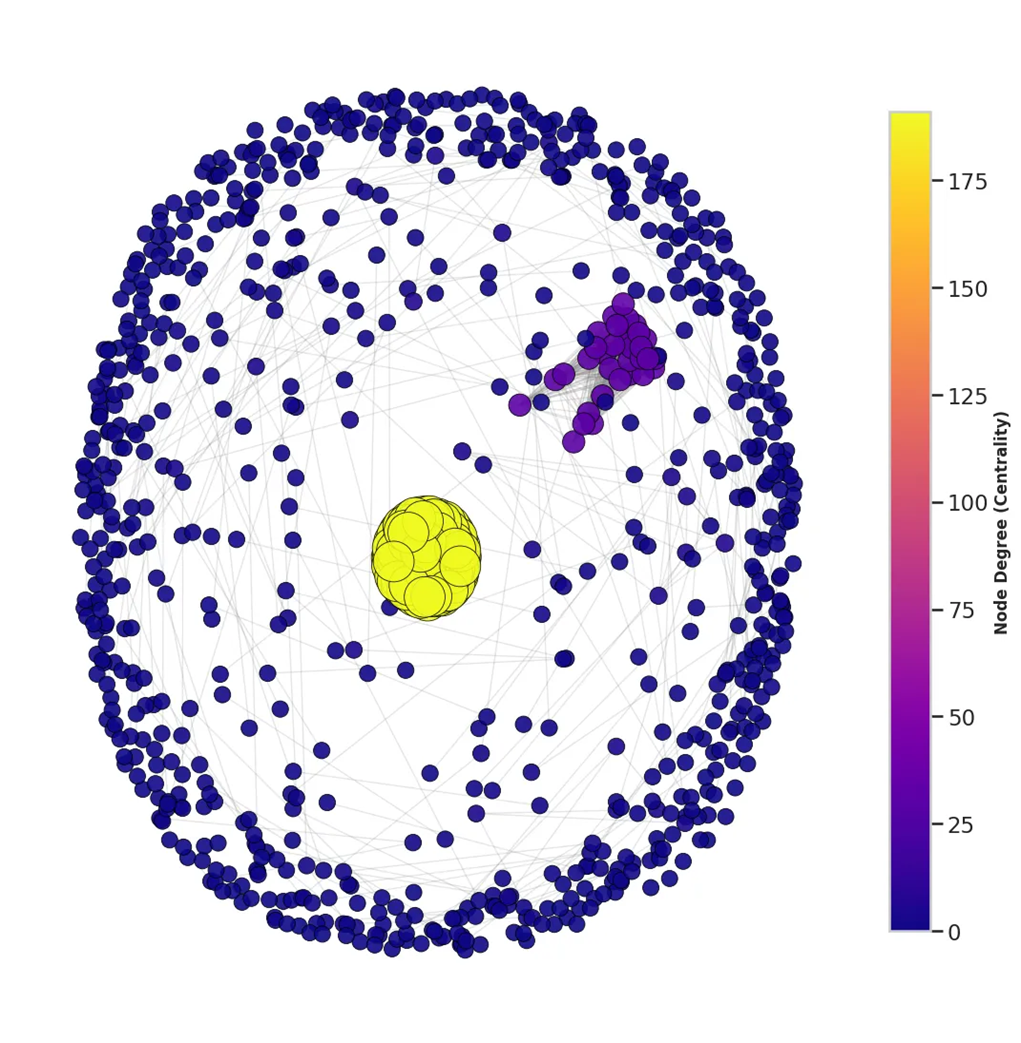}
  \caption{Sampled co-authorship subgraph.}
  \label{fig:graph}
\end{subfigure}
\caption{Characteristics of the experimental subset. (a) Papers per publication year, with bar heights approximated from the original run plot. (b) An illustrative sample of the author co-authorship graph, with node colour and size encoding the number of collaborators.}
\label{fig:data}
\end{figure}

We use the first release of the AMiner citation network~\cite{aminer2010citation}, built by the ArnetMiner system~\cite{tang2008arnetminer}. AMiner lists 629{,}814 computer science papers and more than 632{,}752 citation relationships for this release. For each record we extract the title, authors, publication year, abstract and citation information. To keep computation tractable on a single machine, we draw a random subset of approximately 10{,}000 papers. Figure~\ref{fig:year} shows that their publication years range from the 1950s to 2009 and are concentrated after 1985, with the largest counts in the final years covered. Figure~\ref{fig:graph} shows an illustrative sample of the author co-authorship graph, coloured by the number of collaborators. Most sampled authors have few collaborators, while a small group is densely interconnected.

The pipeline is implemented in Python with NetworkX, PyTorch and PyTorch Geometric. Optuna runs 20 tuning trials, and the final model is trained for 90 epochs with the selected configuration.

Without user relevance judgements, we treat a candidate as relevant when it has the same pseudo-label as the query, and the query itself is excluded from its own list. Because the clusters group papers with similar abstracts and metadata, a shared cluster indicates a shared topic, and cluster agreement is a common proxy for topical relevance when human judgements are unavailable. Under this rule we report mean reciprocal rank (MRR), normalised discounted cumulative gain (NDCG)~\cite{jarvelin2002cumulated} and AUC-ROC, together with pseudo-label validation accuracy.

\section{Results and Discussion}
\label{sec:results}

Table~\ref{tab:results} reports the evaluation results. An MRR of 0.902 indicates that a same-cluster paper usually appears at the top of the list, an NDCG of 0.927 indicates that same-cluster papers are concentrated near the top, and an AUC-ROC of 0.882 indicates that the cosine score separates same-cluster from different-cluster pairs.

\begin{table}[!htb]
\centering
\caption{Pseudo-label classification and retrieval by cluster agreement on the experimental subset.}
\label{tab:results}
\begin{tabular}{lc}
\toprule
Metric & Value \\
\midrule
Pseudo-label validation accuracy & 0.922 \\
Mean reciprocal rank (MRR) & 0.902 \\
Normalised discounted cumulative gain (NDCG) & 0.927 \\
AUC-ROC & 0.882 \\
\bottomrule
\end{tabular}
\end{table}

Cluster agreement offers a label-free way to assess whether the embedding space groups topically related papers, which suits the common setting without user relevance judgements, and these scores indicate that it does. For context, Table~\ref{tab:reported} lists results reported by representative citation and paper recommendation systems on related scholarly datasets.

\begin{table}[!htb]
\centering
\caption{Results as reported in the original papers. Datasets and evaluation protocols differ, so values are indicative rather than directly comparable. Metric cutoffs follow the original papers.}
\label{tab:reported}
\begin{tabular}{llcc}
\toprule
Method & Dataset & MRR & NDCG \\
\midrule
RefSeer~\cite{huang2014refseer} & CiteSeer & 0.529 & -- \\
ClusCite~\cite{ren2014cluscite} & DBLP & 0.548 & -- \\
NPM~\cite{huang2015npm} & CiteSeer & 0.184 & 0.257 \\
Bhagavatula et al.~\cite{bhagavatula2018content} & DBLP & 0.689 & -- \\
JTIE~\cite{xie2021jtie} & AMiner & -- & 0.869 \\
\midrule
Ours & AMiner & 0.902 & 0.927 \\
\bottomrule
\end{tabular}
\end{table}

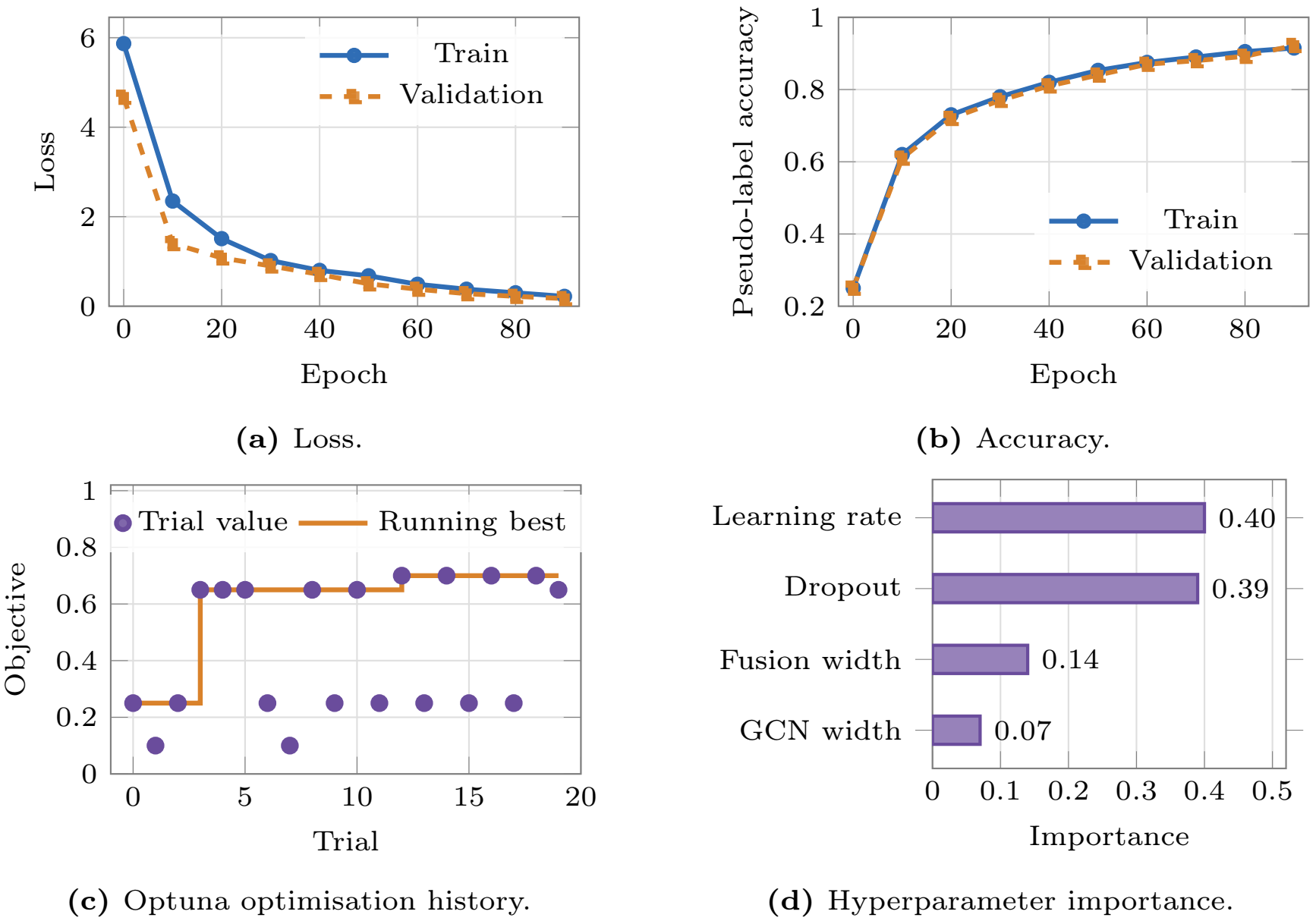
\begin{figure}[!htb]
\centering
\input{figures/tikz/training.tex}
\caption{Training and tuning. (a) Loss and (b) pseudo-label accuracy of the final model at checkpoints every 10 epochs. (c) Objective value of each of the 20 Optuna trials and the running best. (d) Hyperparameter importance scores from the Optuna study. Plotted values are approximated from the original run plots.}
\label{fig:training}
\end{figure}

The training behaviour confirms these results. The training run is shown in Figures~\ref{fig:training}a and~\ref{fig:training}b. The training and validation loss keeps decreasing, with the highest drop in the first 20 epochs, and the pseudo-label validation accuracy increases from roughly 0.25 to 0.922 at epoch 90.

Figures~\ref{fig:training}c and~\ref{fig:training}d summarise the tuning study. The best objective in the 20 shorter tuning cycles is around 0.70 at trial index 12. The learning rate (0.40) and the dropout rate (0.39) are assigned the highest importance scores, followed by the fusion layer size (0.14) and the GCN hidden size (0.07).

\section{Conclusion and Future Work}
\label{sec:conclusion}

This paper addressed the problem of recommending relevant scholarly papers from a large and fast-growing literature. We built a paper graph in which two papers are linked when they share an author or when one cites the other, and we described each paper by the TF-IDF vector of its abstract together with its publication year, number of co-authors and citation count. On this graph, a text-attentive GCN learns one embedding per paper. Its structural branch passes information between co-authored and cited papers, while its attention branch gives more weight to the abstract terms that matter for each paper and less to generic research vocabulary.

Since the corpus offers no relevance judgements, the model was trained on cluster-derived pseudo-labels. On a subset of the AMiner citation network it reaches 92.2\% pseudo-label accuracy, and its rankings recover same-cluster papers with an MRR of 0.902, an NDCG of 0.927 and an AUC-ROC of 0.882. Training converged steadily, and the tuning study showed that the learning rate and the dropout rate influence performance much more than the sizes of the hidden layers. Taken together, these results show that joining collaboration structure, citation links and abstract content in a single embedding yields a coherent space for paper recommendation without any manual labelling.

The approach is also practical for digital libraries and literature search tools. Once the embeddings are computed, recommending papers for any query reduces to a cosine-similarity lookup, and because no labelled data are required, the same pipeline can be applied to other scholarly collections.

Several directions remain for future work. First, the evaluation can be extended to held-out citations, where the true references of a paper serve as relevant items, and to user studies in which researchers judge the recommendations directly. Second, the model can be strengthened with graph attention layers that weight neighbouring papers differently, with inductive neighbourhood sampling to scale to the full corpus and newer data, and with pretrained Transformer encoders in place of TF-IDF for richer text representations. Third, further signals such as research fields, publication venues and author affiliations can be added to the node features. Finally, the learned attention weights can be shown to users to explain why a paper was recommended, which would make the system more transparent and easier to trust.

\bibliographystyle{splncs04_unsort}
\bibliography{refs}

\end{document}

%% file: figures/tikz/pipeline.tex
\begin{tikzpicture}[
  font=\scriptsize,
  box/.style={draw=#1, fill=#1!10, line width=0.9pt, rounded corners=2.5pt,
              align=center, text width=20mm, minimum height=10mm, inner sep=2pt},
  flow/.style={-{Latex[length=2.2mm,width=1.8mm]}, line width=1.3pt, draw=cEdge},
  panel/.style={fill=#1!4, draw=#1!45, rounded corners=4pt, line width=0.6pt},
  head/.style={font=\scriptsize\bfseries, text=#1}]
\node[box=cData]  (A1) at (0, 0.75)  {AMiner citation\\network (V1)};
\node[box=cData]  (A2) at (0,-0.75)  {Parse records:\\authors, year,\\abstract, refs};
\node[box=cFeat]  (F1) at (2.5, 0.75) {TF-IDF abstract\\vectors $\mathbf{t}_i$};
\node[box=cFeat]  (F2) at (2.5,-0.75) {Metadata $\mathbf{m}_i$: year,\\co-authors, citations};
\node[box=cGraph, minimum height=25mm] (G) at (5.0,0) {Paper graph $G$\\[2pt]edges: shared\\author or citation\\[2pt]features: $[\mathbf{t}_i\,\|\,\mathbf{m}_i]$};
\node[box=cModel] (M1) at (7.5, 0.75) {$k$-means\\pseudo-labels};
\node[box=cModel] (M2) at (7.5,-0.75) {GCN + text\\attention, tuned\\with Optuna};
\node[box=cOut]   (O1) at (10.0, 0.75) {Embeddings $\mathbf{z}_i$\\cosine top-$k$};
\node[box=cOut]   (O2) at (10.0,-0.75) {Cluster agreement:\\MRR, NDCG,\\AUC-ROC};
\begin{scope}[on background layer]
\node[panel=cData,  fit=(A1)(A2), inner sep=4pt, label={[head=cData]above:Data}] {};
\node[panel=cFeat,  fit=(F1)(F2), inner sep=4pt, label={[head=cFeat]above:Features}] {};
\node[panel=cGraph, fit=(G)(F1.north-|G)(F2.south-|G), inner sep=4pt, label={[head=cGraph]above:Graph}] {};
\node[panel=cModel, fit=(M1)(M2), inner sep=4pt, label={[head=cModel]above:Learning}] {};
\node[panel=cOut,   fit=(O1)(O2), inner sep=4pt, label={[head=cOut]above:Recommendation}] {};
\end{scope}
\draw[flow] (A1) -- (A2);
\draw[flow] (A1.east) -- (F1.west);
\draw[flow] (A2) -- (F2);
\draw[flow] (A2.south) -- ++(0,-0.42) -| (G.south);
\draw[flow] (F1) -- (F1-|G.west);
\draw[flow] (F2) -- (F2-|G.west);
\draw[flow] (G.east|-M1) -- (M1);
\draw[flow] (G.east|-M2) -- (M2);
\draw[flow] (M1) -- (M2);
\draw[flow] (M2.east) -- ++(0.12,0) |- (O1.west);
\draw[flow] (O1) -- (O2);
\end{tikzpicture}

%% file: figures/tikz/architecture.tex
\begin{tikzpicture}[
  font=\scriptsize,
  box/.style={draw=#1, fill=#1!10, line width=0.9pt, rounded corners=2.5pt,
              align=center, text width=17mm, minimum height=9mm, inner sep=2pt},
  op/.style={draw=#1, fill=#1!18, line width=0.9pt, circle, inner sep=1pt, minimum size=6mm},
  flow/.style={-{Latex[length=2.2mm,width=1.8mm]}, line width=1.3pt, draw=cEdge},
  skip/.style={-{Latex[length=2.2mm,width=1.8mm]}, line width=1.1pt, draw=cEdge, dashed},
  head/.style={font=\scriptsize\bfseries, text=#1, anchor=west}]
\node[box=cGraph] (in1) at (0, 1.0) {Graph $\hat{\mathbf{A}}$,\\features $\mathbf{X}$};
\node[box=cFeat]  (in2) at (0,-1.0) {TF-IDF\\vector $\mathbf{t}_i$};
\node[box=cModel] (g1) at (2.3, 1.0) {GCN layer 1\\+ ReLU};
\node[box=cModel] (g2) at (4.6, 1.0) {GCN layer $L$\\+ ReLU};
\node[op=cModel]  (h)  at (6.55, 1.0) {$\mathbf{h}_i$};
\node[box=cFeat]  (s1) at (2.3,-1.0) {$\tanh(\mathbf{W}_1\mathbf{t}_i)$\\scores};
\node[box=cFeat, text width=19mm]  (s2) at (4.6,-1.0) {$\operatorname{softmax}(\mathbf{W}_2\,\cdot)$\\$\rightarrow\boldsymbol{\alpha}_i$};
\node[op=cFeat]   (mul) at (6.25,-1.0) {$\odot$};
\node[box=cFeat, text width=13mm] (u) at (7.55,-1.0) {$\mathbf{W}_t$ + ReLU\\$\rightarrow\mathbf{u}_i$};
\node[op=cEdge]   (cat) at (8.55, 0) {$\|$};
\node[box=cModel, text width=16mm] (fz) at (9.95, 0) {Fusion layer\\linear, ReLU,\\dropout $\rightarrow\mathbf{z}_i$};
\node[box=cOut, dashed, text width=15mm] (cls) at (11.95, 0.85) {Classifier\\(training only)};
\node[box=cOut, text width=15mm] (rec) at (11.95,-0.85) {Cosine top-$k$\\(inference)};
\node[head=cModel] at (1.4, 1.85) {Structural branch};
\node[head=cFeat]  at (1.4,-2.25) {Text attention branch};
\draw[flow] (in1) -- (g1);
\draw[flow] (g1) -- (g2);
\node[font=\small, text=cModel, fill=white, inner sep=1pt] at (3.45,1.0) {$\cdots$};
\draw[flow] (g2) -- (h);
\draw[flow] (in2) -- (s1);
\draw[flow] (s1) -- (s2);
\draw[flow] (s2) -- (mul);
\draw[skip] (in2.south) -- ++(0,-0.45) -| (mul.south);
\draw[flow] (mul) -- (u);
\draw[flow] (h) -| (cat);
\draw[flow] (u) -| (cat);
\draw[flow] (cat) -- (fz);
\draw[flow] (fz.east) -- ++(0.15,0) |- (cls.west);
\draw[flow] (fz.east) -- ++(0.15,0) |- (rec.west);
\end{tikzpicture}

%% file: figures/tikz/yeardist.tex
\begin{tikzpicture}
\begin{axis}[width=\linewidth, height=4.6cm, ybar, bar width=1.6pt, bar shift=0pt, xmin=1949, xmax=2011, ymin=0, ymax=780,
  xlabel={Publication year}, ylabel={Number of papers},
  tick label style={font=\scriptsize}, label style={font=\scriptsize},
  xtick={1950,1960,1970,1980,1990,2000,2010}, x tick label style={/pgf/number format/1000 sep={}},
  grid=major, grid style={cEdge!15}, axis line style={cEdge!60}]
\addplot[fill=cFeat!75, draw=cFeat, line width=0.3pt] coordinates {
(1952,2)(1953,0)(1954,0)(1955,0)(1956,0)(1957,0)(1958,2)(1959,2)(1960,1)(1961,2)(1962,5)(1963,8)(1964,7)
(1965,5)(1966,5)(1967,8)(1968,5)(1969,15)(1970,12)(1971,20)(1972,22)(1973,24)(1974,35)(1975,33)(1976,36)
(1977,33)(1978,33)(1979,35)(1980,44)(1981,44)(1982,33)(1983,45)(1984,80)(1985,110)(1986,315)(1987,302)
(1988,281)(1989,344)(1990,319)(1991,358)(1992,335)(1993,351)(1994,262)(1995,411)(1996,278)(1997,385)
(1998,347)(1999,385)(2000,508)(2001,398)(2002,413)(2003,280)(2004,205)(2005,375)(2006,385)(2007,630)
(2008,722)(2009,670)};
\end{axis}
\end{tikzpicture}

%% file: figures/tikz/training.tex
\pgfplotsset{
  paperplot/.style={
    width=0.95\linewidth, height=4.1cm,
    tick label style={font=\scriptsize}, label style={font=\scriptsize},
    legend style={font=\scriptsize, draw=none, fill=white, fill opacity=0.85, text opacity=1},
    grid=major, grid style={cEdge!15}, axis line style={cEdge!60},
    every axis plot/.append style={line width=1.2pt}}}
\begin{subfigure}[b]{0.49\linewidth}\centering
\begin{tikzpicture}
\begin{axis}[paperplot, xlabel={Epoch}, ylabel={Loss}, xmin=-3, xmax=93, ymin=0,
  legend pos=north east, legend style={at={(0.97,0.97)}}]
\addplot[color=cFeat, mark=*, mark size=1.3pt] coordinates
  {(0,5.87)(10,2.35)(20,1.51)(30,1.02)(40,0.80)(50,0.68)(60,0.49)(70,0.38)(80,0.30)(90,0.22)};
\addplot[color=cOut, mark=square*, mark size=1.3pt, dashed] coordinates
  {(0,4.67)(10,1.40)(20,1.08)(30,0.90)(40,0.71)(50,0.50)(60,0.38)(70,0.28)(80,0.22)(90,0.17)};
\legend{Train, Validation}
\end{axis}
\end{tikzpicture}
\caption{Loss.}\label{fig:loss}
\end{subfigure}\hfill
\begin{subfigure}[b]{0.49\linewidth}\centering
\begin{tikzpicture}
\begin{axis}[paperplot, xlabel={Epoch}, ylabel={Pseudo-label accuracy}, xmin=-3, xmax=93,
  ymin=0.2, ymax=1.0, legend pos=south east, legend style={at={(0.97,0.05)}}]
\addplot[color=cFeat, mark=*, mark size=1.3pt] coordinates
  {(0,0.25)(10,0.62)(20,0.73)(30,0.78)(40,0.82)(50,0.853)(60,0.875)(70,0.89)(80,0.905)(90,0.915)};
\addplot[color=cOut, mark=square*, mark size=1.3pt, dashed] coordinates
  {(0,0.25)(10,0.61)(20,0.72)(30,0.77)(40,0.81)(50,0.84)(60,0.87)(70,0.88)(80,0.892)(90,0.922)};
\legend{Train, Validation}
\end{axis}
\end{tikzpicture}
\caption{Accuracy.}\label{fig:acc}
\end{subfigure}

\vspace{2pt}
\begin{subfigure}[b]{0.49\linewidth}\centering
\begin{tikzpicture}
\begin{axis}[paperplot, xlabel={Trial}, ylabel={Objective}, xmin=-1, xmax=20,
  ymin=0, ymax=1.02, legend columns=2, legend style={at={(0.5,0.97)}, anchor=north}]
\addplot[only marks, color=cModel, mark=*, mark size=1.6pt] coordinates
  {(0,0.25)(1,0.10)(2,0.25)(3,0.65)(4,0.65)(5,0.65)(6,0.25)(7,0.10)(8,0.65)(9,0.25)
   (10,0.65)(11,0.25)(12,0.70)(13,0.25)(14,0.70)(15,0.25)(16,0.70)(17,0.25)(18,0.70)(19,0.65)};
\addplot[const plot, color=cOut] coordinates
  {(0,0.25)(3,0.65)(12,0.70)(19,0.70)};
\legend{Trial value, Running best}
\end{axis}
\end{tikzpicture}
\caption{Optuna optimisation history.}\label{fig:optuna-hist}
\end{subfigure}\hfill
\begin{subfigure}[b]{0.49\linewidth}\centering
\begin{tikzpicture}
\begin{axis}[paperplot, width=0.78\linewidth, xbar, bar width=7pt, xlabel={Importance}, xmin=0, xmax=0.52, xtick={0,0.1,0.2,0.3,0.4,0.5},
  symbolic y coords={GCN width, Fusion width, Dropout, Learning rate},
  ytick=data, y tick label style={font=\scriptsize}, grid=none, xmajorgrids,
  nodes near coords, nodes near coords style={font=\scriptsize, /pgf/number format/fixed, /pgf/number format/precision=2, /pgf/number format/fixed zerofill},
  scaled x ticks=false, xticklabel style={/pgf/number format/fixed},
  enlarge y limits=0.18]
\addplot[fill=cModel!70, draw=cModel, line width=0.8pt] coordinates
  {(0.07,GCN width)(0.14,Fusion width)(0.39,Dropout)(0.40,Learning rate)};
\end{axis}
\end{tikzpicture}
\caption{Hyperparameter importance.}\label{fig:optuna-imp}
\end{subfigure}